\documentclass[11pt]{article}

\usepackage{headerGF}
\usepackage{newcommandsGF}
\usepackage{shared}
\hypersetup{
  colorlinks=true,linkcolor=magenta!75!black,citecolor=blue,urlcolor=blue,
  pdftitle={A Gaussian Uhlmann theorem},
  pdfauthor={Alessandro Falco, Francesco Albarelli, Vittorio Giovannetti, Oliver Hahn, Shao-Hua Hu, Nikolaos Koukoulekidis, Iman Marvian, Ludovico Lami},
  pdfsubject={Gaussian purifications, fidelity, and polar decomposition},
  bookmarksnumbered=true}

\allowdisplaybreaks[1]
\author{%
Alessandro~Falco$^{1,*}$\quad
Francesco~Albarelli$^{2,3}$\quad
Vittorio~Giovannetti$^{4}$\quad
Oliver~Hahn$^{5}$\\[2pt]
Shao-Hua~Hu$^{1}$\quad
Nikolaos~Koukoulekidis$^{6}$\quad
Iman~Marvian$^{6}$\quad
Ludovico~Lami$^{1}$%
}
\date{}

\begin{document}
\begingroup
\setlength{\topsep}{6pt}
\begin{center}
  {\Large\bfseries A Gaussian Uhlmann theorem\par}
  \vspace{12pt}
  {\large\printauthors\par}
  \vspace{5pt}
  \affiliation{$^{1}$Scuola Normale Superiore, Piazza dei Cavalieri 7,
  56126 Pisa, Italy}
  \affiliation{$^{2}$Universit\`a di Parma, Dipartimento di Scienze Matematiche,
  Fisiche e Informatiche, I-43124 Parma, Italy}
  \affiliation{$^{3}$INFN---Sezione di Milano-Bicocca, Gruppo Collegato di Parma,
  I-43124 Parma, Italy}
  \affiliation{$^{4}$NEST, Scuola Normale Superiore and Istituto Nanoscienze-CNR,
  Piazza dei Cavalieri 7, I-56126 Pisa, Italy}
  \affiliation{$^{5}$Department of Basic Science, The University of Tokyo,
  3-8-1 Komaba, Meguro-ku, Tokyo 153-8902, Japan}
  \affiliation{$^{6}$Duke Quantum Center, Department of Physics, and
  Department of Electrical and Computer Engineering,\\
  Duke University, Durham, North Carolina 27708, USA}
  \begingroup
  \renewcommand{\thefootnote}{*}
  \footnotetext[1]{\href{mailto:alessandro.falco@sns.it}{alessandro.falco@sns.it}}
  \endgroup
\end{center}
\vspace{3pt}
\begin{abstract}
Uhlmann's theorem is a fundamental result in quantum information
theory. It expresses the fidelity between two quantum states as the supremum
of the squared overlap of their purifications.
In this work we prove that, for bosonic Gaussian states on finitely many
modes, not~only can this optimization be restricted to Gaussian
purifications, but the supremum is in fact a maximum.
From a practical point of view, this result makes it possible to reduce
an optimization over infinitely many parameters to one over just
$2m^2+3m$ real parameters, where $m$ is the number of ancillary
modes. We prove an analogous result for fermions. If the two Gaussian
purifications have the same total parity, an even Gaussian unitary on the
ancilla attains the fidelity. If their parities differ, every even unitary
on the ancilla gives zero overlap.

\end{abstract}
\endgroup

\section{Introduction}\label{sec:intro}

Uhlmann's theorem \cite{uhlmann} expresses the fidelity of two states
as the supremum of the squared overlap of their purifications.
For density operators $\op\rho$ and $\op\sigma$ we write
\begin{equation}\label{eq:intro-fidelity-convention}
 F(\op\rho,\op\sigma)\coloneqq\norm{\sqrt{\op\rho}\sqrt{\op\sigma}}_1^2 .
\end{equation}
Every Gaussian state admits a Gaussian purification. The converse holds
because partial trace preserves Gaussianity. This raises a natural question.
\emph{For two Gaussian states, can the optimization in Uhlmann's theorem
be restricted to Gaussian purifications?}
Magnin, Magniez, Leverrier and Cerf \cite[Lemma~2 and discussion on p.~4]{magnin}
posed this question for bosons after showing that Gaussian purifications
of the \emph{same} state differ by a Gaussian unitary on the ancilla.
We answer in the affirmative. In fact, for any two prescribed bosonic
Gaussian purifications, a Gaussian unitary on the ancilla attains the fidelity.

\enlargethispage*{1.5\baselineskip}
\begin{introresultbox}
\noindent\textbf{Main results.}
Fix any two Gaussian purifications $\ket{\Psi_\rho}$ and $\ket{\Psi_\sigma}$
of $\op\rho$ and $\op\sigma$ on a common $n$-mode system $\S$ and
$m$-mode ancilla $\A$.

\medskip
\noindent\emph{Bosons.}
The supremum is a \emph{maximum}, even for states with pure modes.
Writing $\GA$ for the group of all Gaussian unitaries on $\A$,
including displacements, we have
\begin{equation}\label{eq:introduction-main-result}
 F(\op\rho,\op\sigma)
 =\max_{\op U_\A\in\GA}
 \abs*{\bra{\Psi_\rho}(\I_\S\otimes\op U_\A)\ket{\Psi_\sigma}}^2 .
\end{equation}

\noindent\emph{Fermions.}
Let $\GF$ be the group of even Gaussian unitaries on $\A$.
If the two purifications have the same total parity,
\eqref{eq:introduction-main-result} holds with $\GF$ in place of $\GA$.
If their total parities differ, every unitary in $\GF$ gives zero overlap.
\end{introresultbox}

For arbitrary fixed purifications on an infinite-dimensional ancilla,
even the supremum over \emph{all} ancillary unitaries need not be attained
(see the example in \sectionref{sec:BGU}).

The global phase drops out of \eqref{eq:introduction-main-result}.
For bosons, there are $\dim\Sp(2m,\mathbb R)=m(2m+1)$ real parameters
for the symplectic matrix and $2m$ for the displacement, giving
$2m^2+3m$ in total. For fermions, the search space
has dimension $\dim\SO(2m)=m(2m-1)$ \cite[Table~I]{hacklBianchi2021}.

\Needspace{9\baselineskip}
\paragraph{Proof outline.}
For the canonical bosonic purifications the vectors are the positive square
roots of the two density operators, viewed as Hilbert--Schmidt vectors.
Set
\begin{equation}\label{eq:standing-X-Y-definitions}
 \op X\coloneqq\sqrt{\op\rho}\sqrt{\op\sigma},\qquad
 \op Y\coloneqq\op X\op X^\dagger .
\end{equation}
The overlap amplitude is $\Tr(\op X\op U^T)$. To make it equal to
$\sqrt{F(\op\rho,\op\sigma)}=\Tr\sqrt{\op Y}$, it suffices to find a Gaussian unitary satisfying
$\op X\op U^T=\sqrt{\op Y}$. One might try to solve for $\op U^T$
by inversion. Even for a faithful thermal state the inverse is
unbounded, and a pure mode gives a kernel.
Instead, view $\op X$ and $\sqrt{\op Y}$ themselves as vectors. After
normalization, both purify the state $\op Y/\Tr\op Y$. We show that
both vectors are Gaussian, so a Gaussian unitary on the second factor
relates them. This unitary attains the fidelity. Its action on correlated
modes is fixed. Uncorrelated vacuum modes account for the remaining freedom.

\begin{remark}
Our proof of the Gaussian Uhlmann theorem requires no explicit formula
for Gaussian fidelity. Such formulas are known for bosons
\cite{Marian2012,bbp} and fermions \cite{swingle}.
\end{remark}

\paragraph{Relation to previous work.}
Earlier constructions cover two-mode squeezed thermal states \cite[Sec.~3.5]{Marian2003},
displaced thermal states \cite[Sec.~III and note~16]{marian} and a
one-mode squeezed family \cite[Sec.~3.3]{ruan}.
Neretin gives normal forms for centered Gaussian kernels
\cite[Ch.~1, Theorem~10.1 and Ch.~6, Theorem~1.3(a)]{neretin}.
Derezi\'nski and Karczmarczyk identify a metaplectic polar factor
for centered Gaussian Weyl symbols under a nondegeneracy assumption
\cite[Sec.~11, Theorem~22]{dk}. Our kernel construction allows both
displacements and pure modes.
Oh~et~al.~\cite{Oh2019} derived the Gaussian form of the
Fuchs--Caves observable for optimal fidelity measurements.
Their analysis leaves open whether the associated unitary,
whose transpose maximizes the overlap of canonical purifications, can be
chosen Gaussian.

\paragraph{Paper outline.}
\sectionref{sec:BQS} recalls the structure of bosonic Gaussian purifications.
\sectionref{sec:BGU} proves the bosonic theorem for canonical and prescribed
purifications and characterizes all Gaussian maximizers.
\sectionref{sec:FGU} establishes the fermionic counterpart and explains
the role of total parity.

\section{Bosonic Gaussian states and their purifications}\label{sec:BQS}

We will use two facts about a pure Gaussian state. Its marginal on
either side is Gaussian, and specifying one marginal fixes the
purification up to a Gaussian unitary on the other side. The second
fact will be applied to an auxiliary state built from both inputs
(see the proof of \autoref{theo:gaussian-uhlmann-main}).

For $n$ bosonic modes, the canonical commutation relations are
$[\op R_j,\op R_k]=i(\Omega_n)_{jk}\I$, where
$\R\coloneqq\nobreak(\op Q_1,\ldots,\op Q_n,\op P_1,\ldots,\op P_n)^T$,
$\Omega_1\coloneqq\bigl(\begin{smallmatrix}0&1\\-1&0\end{smallmatrix}\bigr)$
and $\Omega_n\coloneqq\Omega_1\otimes I_n$.
Here $I_n$ denotes the $n\times n$ identity matrix.
The first moments are $\r_\rho\coloneqq\Tr(\op\rho\,\R)$. We use the covariance
\begin{equation}\label{eq:covariance-matrix}
 (V_\rho)_{jk}\coloneqq\Tr\!\left[\op\rho\,
 \{\op R_j-(\r_\rho)_j,\op R_k-(\r_\rho)_k\}\right] .
\end{equation}
For states with finite mean photon number, the expectation in
{\hypersetup{linkcolor=black}\eqref{eq:covariance-matrix}} is understood in
the sense of quadratic forms.
With our normalization, $V_{\rm vac}=I_{2n}$.

For $\vb{z},\vb{w}\in\mathbb R^{2n}$ we use the \emph{Weyl relations}
\cite[Eqs.~(189)--(190)]{Seshadreesan2018RenyiGaussian}
\begin{align}
 \op D(\vb{z})&\coloneqq\exp(-i\vb{z}^T\Omega_n\R),&
 \op D(\vb{z})^\dagger&=\op D(-\vb{z}),\label{eq:displacement-operator}\\
 \op D(\vb{z})\op D(\vb{w})&=e^{-i\vb{z}^T\Omega_n\vb{w}/2}\op D(\vb{z}+\vb{w}),&
 \op D(\vb{z})^\dagger\R\op D(\vb{z})&=\R+\vb{z}\I .\label{eq:displacement-composition}
\end{align}
For real $S$ with $S\Omega_n S^T=\Omega_n$, let $\op U_S$ be a
metaplectic lift, so $\op U_S\op D(\vb{z})\op U_S^\dagger=\op D(S\vb{z})$.
Every \emph{Gaussian unitary} has the form
\begin{equation}\label{eq:physical-gaussian-unitary-factorization}
 \op U=e^{i\theta}\op D(\vb{d})\op U_S,\qquad
 \op U^\dagger\R\op U=S\R+\vb{d}\I .
\end{equation}
By the Stone--von Neumann theorem, each $(S,\vb{d})$ admits a unitary
implementer unique up to phase.
The moments transform as $\r\mapsto S\r+\vb{d}$ and $V\mapsto SVS^T$.

\begin{remark}[Fock transpose]\label{rem:gaussian-transpose}
The Hermite functions are real. Conjugation in the Fock basis therefore
reverses momenta, sending $\R$ to $T\R$ with $T\coloneqq I_n\oplus(-I_n)$.
The conjugate of a Gaussian unitary has data $(TST,T\vb{d})$. Its
transpose, the conjugate of the adjoint, is Gaussian as well.
\end{remark}

A \emph{one-mode thermal state} with mean occupation $N$ and covariance
$(2N+\nobreak 1)I_2$ is
\begin{equation}\label{eq:therma_state}
 \op\tau(N)\coloneqq\frac{1}{N+1}\sum_{k\geq0}
 \left(\frac{N}{N+1}\right)^k\ketbra{k},\qquad
 \op\tau(0)=\ketbra{0}.
\end{equation}
An \emph{$n$-mode Gaussian state} is a product of such states in suitable
coordinates,
\begin{equation}\label{eq:gaussState}
 \op\rho=\op D(\r_\rho)\op U_S
 \left[\bigotimes_{j=1}^n\op\tau(N_j)\right]
 \op U_S^\dagger\op D(-\r_\rho) .
\end{equation}
By Williamson's theorem \cite{williamson,simon} the covariance has
the form $V_\rho=S(D\oplus D)S^T$ with $D_{jj}=\nu_j\coloneqq 2N_j+1$.
The state is \emph{pure} when every $\nu_j=1$, and \emph{faithful} when every
$\nu_j>1$. \emph{Faithfulness} means $\ker\op\rho=\{0\}$.
A density operator on an infinite-dimensional space is compact,
so even in this case it has no bounded inverse.

Every marginal of a Gaussian state is Gaussian, since tracing out a
subsystem amounts to setting the corresponding Weyl variables of the
characteristic function to zero.

\paragraph{Gaussian purifications.}
Fix the Fock bases on the two registers, using a conjugate copy for
the canonical ancilla. For \emph{Hilbert--Schmidt operators}
$\op M=\sum_{j,k}M_{jk}\ket j\!\bra k$ and $\op N$, we use the
\emph{vectorization} and inner product
\begin{equation}\label{eq:representative_vector_properties}
 \kett{\op M}\coloneqq\sum_{j,k}M_{jk}\ket j_\S\ket k_\A,\qquad
 \hsinner{\op M}{\op N}\coloneqq\Tr(\op M^\dagger\op N).
\end{equation}
We use $\|\cdot\|_2$ for the Hilbert--Schmidt norm and
$\|\cdot\|_1$ for the trace norm. A bar denotes entrywise conjugation
and a superscript $T$ denotes transpose. For bounded $\op B,\op C$,
\begin{equation}\label{eq:repr_vect_prop}
 (\op B\otimes\op C)\kett{\op M}=\kett{\op B\op M\op C^T},\qquad
 \Tr_\A\!\left(\kett{\op M}\braa{\op M}\right)=\op M\op M^\dagger .
\end{equation}
Both identities follow first on finite matrices and then by
Hilbert--Schmidt convergence. For a density operator $\op\rho_\S$,
taking $\op M=\sqrt{\op\rho_\S}$ gives its \emph{canonical purification} with
marginals $\op\rho_\S$ and $(\op\rho^T)_\A$,
\begin{equation}\label{eq:canonical_purification}
 \ket{\psi_\rho^0}_{\S\A}\coloneqq\kett{\sqrt{\op\rho_\S}} .
\end{equation}
For the thermal state \eqref{eq:therma_state}, this is the
\emph{two-mode squeezed vacuum}
\begin{equation}\label{pair}
 \kett{{\textstyle\sqrt{\op\tau(N)}}}=\frac{1}{\sqrt{N+1}}
 \sum_{k\geq0}\left(\frac{N}{N+1}\right)^{k/2}\ket{k,k}.
\end{equation}
The product of $m$ such pairs with mean occupations
$\vb{N}=(N_1,\ldots,N_m)$ is the vectorization of
\begin{equation}\label{svd}
 \op\Lambda_{\vb{N}}\coloneqq\bigotimes_{j=1}^m\sqrt{\op\tau(N_j)} .
\end{equation}
If $N_j=0$, the $j$th pair reduces to $\ket{0,0}$, so its ancillary mode
can be omitted. More generally, if $\op\rho=\ketbra{\phi}$, then
$\ket{\psi_\rho^0}=\ket{\phi}\otimes\ket{\bar\phi}$.

The canonical purification of a Gaussian state is Gaussian
\cite[Eq.~(4) and the discussion that follows]{magnin}.

\Needspace{20\baselineskip}
We recall the following standard properties of Gaussian purifications.

\begin{resultbox}[breakable=false]
\begin{proposition}[Gaussian purifications]
\label{prop:gaussian-purification-orbit}
Let $\op\rho$ be an $n$-mode Gaussian state with covariance matrix
$V_\rho$. Then the following hold.
\begin{enumerate}[label=(\roman*),ref=(\roman*),font=\normalfont\bfseries,
                  widest=iii,leftmargin=*,topsep=4pt,itemsep=3pt,parsep=0pt]
\item\label{item:minimum-ancilla}
{\normalfont\bfseries Minimum number of ancillary modes.}
The minimum number of ancillary modes in a pure Gaussian purification
of $\op\rho$ is
\begin{equation}\label{eq:b-rank}
 r(\op\rho)\coloneqq\#\{j:\nu_j(V_\rho)>1\},
\end{equation}
where the $\nu_j$ are the symplectic eigenvalues of $V_\rho$, counted
with multiplicity.
\item\label{item:mode-decomposition}
{\normalfont\bfseries Mode decomposition.}
Up to local Gaussian unitaries, every such purification is a tensor
product of $r(\op\rho)$ two-mode squeezed vacua of the form \eqref{pair},
one for each $\nu_j>1$, and vacuum states on the remaining modes.
\item\label{item:local-equivalence}
{\normalfont\bfseries Local equivalence.}
For each $m\geq r(\op\rho)$, any two such purifications on $m$
ancillary modes are related by a Gaussian unitary acting on the
ancilla alone.
\end{enumerate}
\end{proposition}
\end{resultbox}
\begin{proof}[Proof sketch]\leavevmode
\begin{enumerate}[label=(\roman*),font=\normalfont\bfseries,
                  widest=iii,leftmargin=*,topsep=3pt,itemsep=3pt,parsep=0pt]
\item Each mixed Williamson mode needs its own partner
\cite[Sec.~II.F]{windt}. Purifying only these modes as in \eqref{pair}
attains the minimum \eqref{eq:b-rank}.
\item By \cite[Theorem~1]{botero}, local Gaussian unitaries reduce any
such purification to pairs \eqref{pair} and vacuum modes. The system
marginal fixes the pairs through $N_j=(\nu_j-1)/2$.
\item As in the case $m=n$ \cite[Lemma~2]{magnin}, center both purifications
and use the same Williamson basis on $\S$. In local Williamson coordinates,
only modes with equal symplectic eigenvalues $v$ are correlated.
Each cross block $C_v$ satisfies \cite[Eqs.~(20)--(23)]{botero}
\begin{equation}\label{eq:orbit-sector}
 C_v C_v^T=(v^2-1)I_{\S,v},\qquad
 C_v^T C_v=(v^2-1)I_{\A,v}.
\end{equation}
For $v>1$, $C_v/\sqrt{v^2-1}$ is orthogonal and antisymplectic
\cite[Eqs.~(23)--(26)]{botero}. Thus an orthogonal symplectic
transformation on $\A$ matches the two cross blocks while preserving
the marginals. Both blocks vanish at $v=1$.
Undoing the coordinate changes cancels the common system transformation,
leaving a Gaussian unitary on $\A$ that can absorb the overall phase.\qedhere
\end{enumerate}
\end{proof}

\Needspace{10\baselineskip}
\section{Bosonic Gaussian Uhlmann theorem}\label{sec:BGU}

We recall a standard closure property of Gaussian integral operators,
expressed here in terms of vectorization. See \cite[Ch.~1, Theorem~4.2]{neretin}
for centered kernels and \cite[Eqs.~(4)--(5)]{Scutaru1998} for displaced
one-mode states.

\begin{lemma}[Bosonic Gaussian kernel product]\label{lem:gaussian-kernel-product}
Let $\op M_1,\op M_2$ be composable Hilbert--Schmidt operators between
finite-mode Fock spaces. If their vectorizations are nonzero multiples
of pure Gaussian vectors, then so is $\kett{\op M_1\op M_2}$.
\end{lemma}
\begin{proof}[Proof sketch]
Since Hermite functions are real, the wave function of $\kett{\op M}$
is the kernel $K_M$. Thus
\begin{equation}\label{eq:kernel-composition}
 K_{M_1M_2}(\vb{x},\vb{y})=\int K_{M_1}(\vb{x},\vb{z})K_{M_2}(\vb{z},\vb{y})\,d\vb{z} .
\end{equation}
Each kernel has the form $c\exp(-\vb{u}^T G\vb{u}/2+\vb{h}^T\vb{u})$ with $G=G^T$ and
$\operatorname{Re}G>0$. The quadratic block in $\vb{z}$ thus has positive
definite real part. Gaussian integration \cite[Ch.~1, Theorem~1.7]{neretin}
gives a nonzero Gaussian in $(\vb{x},\vb{y})$, which is square-integrable since
$\op M_1\op M_2$ is Hilbert--Schmidt.
\end{proof}

\begin{mainresultbox}[coltitle=white,colbacktitle=snsblue,colback=snsblue!3!white,colframe=snsblue]{Bosonic Gaussian Uhlmann theorem for canonical purifications}
\begin{theorem}\label{theo:gaussian-uhlmann-main}
Let $\op\rho$ and $\op\sigma$ be $n$-mode Gaussian states and let
$\ket{\psi_\rho^0}$ and $\ket{\psi_\sigma^0}$ be their canonical
purifications on $n$ ancillary modes. Then
\begin{equation}\label{eq:gaussian-uhlmann-supremum}
 F(\op\rho,\op\sigma)
 =\max_{\op U_\A\in\GA}
 \abs*{\bra{\psi_\rho^0}(\I_\S\otimes\op U_\A)\ket{\psi_\sigma^0}}^2 .
\end{equation}
One can choose the phase of a Gaussian maximizer so that
$\sqrt{\op\rho}\sqrt{\op\sigma}\,\op U^T
=\sqrt{\sqrt{\op\rho}\,\op\sigma\sqrt{\op\rho}}$.
\end{theorem}
\end{mainresultbox}

\begin{proof}
Let $\op X$ and $\op Y$ be as in \eqref{eq:standing-X-Y-definitions}.
Since both square roots are Hilbert--Schmidt, $\op X$ is trace class.
By \eqref{eq:representative_vector_properties}--\eqref{eq:canonical_purification}
and trace duality, for any ancillary unitary $\op U_\A$,
\begin{equation}\label{eq:3.9}
 \bigl|\bra{\psi_\rho^0}(\I_\S\otimes\op U_\A)\ket{\psi_\sigma^0}\bigr|
 =\bigl|\Tr(\op X\op U^T)\bigr|
 \leq\|\op X\|_1=\Tr{\textstyle\sqrt{\op Y}}=\sqrt{F(\op\rho,\op\sigma)}.
\end{equation}
The first equality also holds without the absolute values.
To attain this bound, it suffices to find a Gaussian unitary satisfying
$\op X\op U^T=\sqrt{\op Y}$.

\Needspace{6\baselineskip}
Since the canonical purifications in \eqref{eq:canonical_purification}
are Gaussian, we can apply
\autoref{lem:gaussian-kernel-product} to $\sqrt{\op\rho}$ and
$\sqrt{\op\sigma}$. Thus $\kett{\op X}$ is a nonzero multiple of
a pure Gaussian vector. By \eqref{eq:repr_vect_prop},
its unnormalized system marginal is $\op Y$. Hence, after normalization,
$\kett{\op X}$ and $\kett{\sqrt{\op Y}}$ are Gaussian purifications of
the \emph{same} state.\footnotemark{}
By \autoref{prop:gaussian-purification-orbit}\ref{item:local-equivalence},
a Gaussian unitary $\op U_\A$ on the ancilla maps the first vector to
the second. Since vectorization is injective, we have
\begin{equation}\label{eq:gaussian-support-extension}
 (\I\otimes\op U_\A)\kett{\op X}=\kett{{\textstyle\sqrt{\op Y}}}
 \quad\overset{\eqref{eq:repr_vect_prop}}{\Longleftrightarrow}\quad
 \op X\op U^T={\textstyle\sqrt{\op Y}}.
\end{equation}
\footnotetext{Since
$\|\op X\|_2=\|\sqrt{\op Y}\|_2=\sqrt{\Tr\op Y}$, the common normalization
factor cancels in \eqref{eq:gaussian-support-extension}.}%
Taking the trace yields
$\Tr(\op X\op U^T)=\Tr\sqrt{\op Y}=\sqrt{F(\op\rho,\op\sigma)}$,
so the upper bound is attained.
\end{proof}

\begin{remark}[Pure modes]\label{rem:bosonic-pure-modes}
The proof does not require either input to be faithful. In particular,
the maximum in \eqref{eq:gaussian-uhlmann-supremum} is attained even
for mixed Gaussian states with one or more pure~Williamson~modes.
\end{remark}

\begin{proposition}[Uniqueness for faithful inputs]\label{prop:polar-optimizer-gaussian}
If $\op\rho$ and $\op\sigma$ are \emph{faithful}, the Gaussian maximizer
$\op U_\A$ in \eqref{eq:gaussian-uhlmann-supremum} is \emph{unique} up to a global
phase among all ancillary unitaries. With the phase chosen so that the
overlap is positive, $\op U^T$ is the polar factor of $\op X^\dagger$ and satisfies
\begin{equation}\label{eq:ansatz-polar-unitary}
 \op U^T=\operatorname{cl}(\op X^\dagger\op Y^{-1/2}),
\end{equation}
where $\Dom(\op Y^{-1/2})=\Ran(\sqrt{\op Y})$ and
$\operatorname{cl}$ denotes graph closure.
\end{proposition}
\begin{proof}
Choose $\op U_\A$ as in \eqref{eq:gaussian-support-extension}. Then
$\op X^\dagger=\op U^T\sqrt{\op Y}$ with $\sqrt{\op Y}=|\op X^\dagger|$.
Even without faithfulness, $\op U^T$ is a Gaussian unitary
(\autoref{rem:gaussian-transpose}) extending the polar partial isometry
of $\op X^\dagger$ from $\operatorname{supp}\op Y$.
For faithful inputs, $\op X^\dagger=\sqrt{\op\sigma}\sqrt{\op\rho}$ is
injective, so $\sqrt{\op Y}$ has dense range. On this range,
$\op X^\dagger\op Y^{-1/2}$
agrees with $\op U^T$, proving \eqref{eq:ansatz-polar-unitary}.

Let $\op V_\A$ be any maximizer with positive overlap. Then \eqref{eq:3.9} gives
$\Tr(\op X\op V^T)=\Tr\sqrt{\op Y}$.
Since $\op X=\sqrt{\op Y}(\op U^T)^\dagger$ and
$\|\op Y^{1/4}\|_2^2=\Tr\sqrt{\op Y}<\infty$, expanding the squared
Hilbert--Schmidt norm gives
\mbox{$\|(\op V^T-\op U^T)\op Y^{1/4}\|_2^2
=2\bigl(\Tr\sqrt{\op Y}-\operatorname{Re}\Tr(\op X\op V^T)\bigr)=0$}.
Thus $\op V^T$ and $\op U^T$ agree on the dense range of $\op Y^{1/4}$
and hence everywhere.
\end{proof}

\paragraph{Prescribed purifications.}
For $m\geq n$, the canonical result extends to arbitrary Gaussian
purifications by adjoining vacuum modes and applying
\autoref{prop:gaussian-purification-orbit}\ref{item:local-equivalence}.
To cover smaller ancillas as well, we work directly on the given $m$ modes.

Let $\ket{\Psi_\rho}=\kett{\op R_\rho}$ and $\ket{\Psi_\sigma}=\kett{\op R_\sigma}$
be arbitrary purifications of $\op\rho$ and $\op\sigma$ on a common ancilla.
Define their \emph{transition operator}
\begin{equation}\label{eq:T}
 \op T\coloneqq\Tr_\S\bigl(\ket{\Psi_\sigma}\bra{\Psi_\rho}\bigr)
       =(\op R_\rho^\dagger\op R_\sigma)^T .
\end{equation}
For every ancillary unitary $\op U$,
\begin{equation}\label{tracestatement}
 \bra{\Psi_\rho}(\I_\S\otimes\op U)\ket{\Psi_\sigma}=\Tr(\op U\op T),\quad
 \|\op T\|_1^2=F(\op\rho,\op\sigma),\quad
 \|\op T\|_2^2=\Tr(\op\rho\op\sigma).
\end{equation}
The first identity follows by partial trace. For the other two, the polar
decompositions $\op R_\rho=\sqrt{\op\rho}\,\op V_\rho$ and
$\op R_\sigma=\sqrt{\op\sigma}\,\op V_\sigma$ give
$\op T^T=\op V_\rho^\dagger\op X\op V_\sigma$.
The operators $\op V_\rho^\dagger$ and $\op V_\sigma^\dagger$ act
isometrically on the respective supports of $\op\rho$ and $\op\sigma$.
Thus $\op T^T$ and $\op X$ have the same nonzero singular values,
including multiplicities. Transposition preserves these values, and
$\|\op X\|_2^2=\Tr(\op\rho\op\sigma)$.

\begin{resultbox}
\begin{lemma}[Optimality for fixed purifications]\label{tracelemma}
Let $\ket{\Psi_\rho}$ and $\ket{\Psi_\sigma}$ be purifications of
$\op\rho$ and $\op\sigma$ on a common ancilla, with $\op T$ as in
\eqref{eq:T}. For every ancillary unitary $\op U$,
\begin{equation}\label{eq:support}
 \bigl|\bra{\Psi_\rho}(\I_\S\otimes\op U)\ket{\Psi_\sigma}\bigr|^2
 =F(\op\rho,\op\sigma)
 \quad\Longleftrightarrow\quad
 \op U\op T=e^{i\phi}|\op T|\quad\text{for some }\phi\in\mathbb R.
\end{equation}
\end{lemma}
\end{resultbox}
\begin{proof}
If $\op T=0$, both conditions hold for every $\op U$ by \eqref{tracestatement}.
Otherwise write $\op T=\sum_j s_j\ket{u_j}\bra{v_j}$ with $s_j>0$.
By \eqref{tracestatement}, attaining $F(\op\rho,\op\sigma)$ is equivalent to
$|\sum_j s_j\bra{v_j}\op U\ket{u_j}|=\sum_j s_j$.
This holds exactly when $\op U\ket{u_j}=e^{i\phi}\ket{v_j}$ for every $j$
with the same phase, which is the operator identity in \eqref{eq:support}.
\end{proof}

\begin{remark*}
For the canonical pair, $\op T=\op X^T$ and $|\op T|=(\sqrt{\op Y})^T$.
Transposing the operator identity in \eqref{eq:support} gives
$\op X\op U^T=e^{i\phi}\sqrt{\op Y}$, which reduces to
\eqref{eq:gaussian-support-extension} for positive overlap.
\end{remark*}

\begin{example*}[A supremum without a maximum]
For $N>0$, compare \eqref{pair} with the purification obtained by
replacing $\ket{k}_\A$ with $\ket{k+1}_\A$. Both purify the same thermal
state, yet unit overlap would require $\op U\ket{k+1}=e^{i\phi}\ket k$
for every $k\geq0$, leaving no image for $\ket0$.
Backward cyclic shifts on $\ket0,\ldots,\ket K$ give overlaps tending
to one as $K\to\infty$. By
\autoref{prop:gaussian-purification-orbit}\ref{item:local-equivalence},
the shifted purification cannot be Gaussian.
\end{example*}

\medskip
\noindent We now fix two Gaussian purifications $\ket{\Psi_\rho}$ and
$\ket{\Psi_\sigma}$ of $\op\rho$ and $\op\sigma$ with a common $m$-mode
ancilla and ask two questions. \emph{Can we attain the fidelity by applying
a Gaussian unitary to the ancilla of $\ket{\Psi_\sigma}$? If so, which
Gaussian unitaries attain it?}

To solve \eqref{eq:support}, we use the mode decomposition of $\kett{\op T}$.
By \eqref{eq:T}, $\op T=\op R_\sigma^T\overline{\op R_\rho}$.
Swapping the registers of $\ket{\Psi_\sigma}$ and conjugating
$\ket{\Psi_\rho}$ in the Fock basis preserve Gaussianity.
Thus \autoref{lem:gaussian-kernel-product} implies that $\op T\ne0$ and
$\kett{\op T}/\|\op T\|_2$ is Gaussian.

\Needspace{12\baselineskip}
By \autoref{prop:gaussian-purification-orbit}\ref{item:mode-decomposition}
and \eqref{svd},
there are Gaussian unitaries $\op L,\op R$ and a vector
$\vb{N}\in[0,\infty)^m$ such that
$\kett{\op T}/\|\op T\|_2=(\op L\otimes\op R)\kett{\op\Lambda_{\vb{N}}}$
with $N_j=0$ for vacuum pairs. Here we have absorbed the overall phase
into $\op L$. By \eqref{eq:repr_vect_prop},
\begin{equation}\label{eq:transition-factorization}
 \op T=\|\op T\|_2\,\op L\op\Lambda_{\vb{N}}\op R^T .
\end{equation}

\begin{mainresultbox}[coltitle=white,colbacktitle=snsblue,colback=snsblue!3!white,colframe=snsblue]{Bosonic Gaussian Uhlmann theorem for prescribed purifications}
\begin{theorem}\label{theo:gaussian-uhlmann-purifications}
Let $\op\rho$ and $\op\sigma$ be $n$-mode Gaussian states and let
$\ket{\Psi_\rho}$ and $\ket{\Psi_\sigma}$ be given Gaussian purifications
of $\op\rho$ and $\op\sigma$, respectively, on a common ancilla $\A$ of
$m\geq\max\{r(\op\rho),r(\op\sigma)\}$ modes. Then
\begin{equation}\label{eq:prescribed-maximum}
 F(\op\rho,\op\sigma)=\max_{\op U_\A\in\GA}
 \abs*{\bra{\Psi_\rho}(\I_\S\otimes\op U_\A)\ket{\Psi_\sigma}}^2 .
\end{equation}
One can choose $\op U=\overline{\op R}\,\op L^\dagger$ as a maximizer,
where $\op L$ and $\op R$ are Gaussian unitaries as in
\eqref{eq:transition-factorization}.
\end{theorem}
\end{mainresultbox}
\begin{proof}
By \autoref{rem:gaussian-transpose}, $\op U=\overline{\op R}\,\op L^\dagger$ is Gaussian.
Since $\op R^T=(\overline{\op R})^\dagger$ and $\op\Lambda_{\vb{N}}\geq0$, we have
\mbox{$\op U\op T=\|\op T\|_2\,\overline{\op R}\op\Lambda_{\vb{N}}\op R^T=|\op T|$}.
Thus $\op U$ attains $F(\op\rho,\op\sigma)$ by \eqref{eq:support}.
The upper bound follows from \eqref{tracestatement} by trace duality.
\end{proof}

\begin{proposition}[All Gaussian maximizers]\label{prop:prescribed-maximizers}
In the factorization \eqref{eq:transition-factorization} of $\op T$,
list the $k$ modes with $N_j>0$ first.
Up to a global phase, the Gaussian maximizers in \eqref{eq:prescribed-maximum} are precisely
\begin{equation}\label{eq:prescribed-maximizers}
 \op U=\overline{\op R}\,(\I\otimes\op W)\,\op L^\dagger ,
\end{equation}
where $\op W$ ranges over passive Gaussian unitaries on the last $m-k$
modes. The family is parametrized by $\mathrm U(m-k)$. The maximizer
is unique up to phase if and only if $k=m$.
\end{proposition}
\begin{proof}
By \autoref{tracelemma}, a Gaussian unitary $\op U$ is optimal exactly
when, up to phase, $\op R^T\op U\op L$ fixes the support of $\op\Lambda_{\vb{N}}$
pointwise. This is the full Fock space of the first $k$ modes tensored
with the vacuum on the rest. Fixing the vacuum forces zero displacement
and an orthogonal symplectic matrix. The resulting passive unitary fixes
the first $k$ one-particle states, so it mixes only the last $m-k$ modes.
Conversely, any such mixing fixes the support pointwise, proving
\eqref{eq:prescribed-maximizers}. For $m=0$ only the global phase remains.
\end{proof}

\begin{remark}[Uniqueness for faithful inputs]\label{rem:faithful-prescribed}
If both inputs are faithful, $\op X^T$ is injective, so $k=n$ for the
canonical pair. By \autoref{prop:gaussian-purification-orbit}\ref{item:local-equivalence},
the same holds for any prescribed Gaussian purifications, since adjoining
vacuum modes and applying local Gaussian unitaries preserve $k$.
The maximizer is unique up to a global phase among \emph{all} ancillary
unitaries if and only if $m=n$.\footnote{For $m=n$, write
$\ket{\Psi_\rho}=(\I_\S\otimes\op G_\rho)\ket{\psi_\rho^0}$ and
$\ket{\Psi_\sigma}=(\I_\S\otimes\op G_\sigma)\ket{\psi_\sigma^0}$
for Gaussian unitaries $\op G_\rho,\op G_\sigma$.
If $\op U_0$ is a maximizer in \eqref{eq:gaussian-uhlmann-supremum}, then
$\op U=\op G_\rho\op U_0\op G_\sigma^\dagger$ is a maximizer in
\eqref{eq:prescribed-maximum}. Uniqueness up to phase follows from
\autoref{prop:polar-optimizer-gaussian}.}
For $m>n$, the Gaussian maximizers modulo phase are parametrized by
$\mathrm U(m-n)$.
\end{remark}

\begin{remark}[No continuous choice of maximizer]\label{rem:no-continuous-optimizer}
\emph{If the purifications vary continuously, can we always choose a
maximizing unitary continuously? The answer is no.}
Take two copies of \eqref{pair} with $N=|t|$ and apply parity to the
ancilla of the second copy only for $t>0$. Both tend to $\ket{0,0}$ as
$t\to0$. For $t\ne0$ all Schmidt coefficients are positive, so the
maximizer is unique up to phase. It is the identity for $t<0$ and
parity for $t>0$. No choice of phase makes these limits agree.
\end{remark}

\Needspace{14\baselineskip}
\section{The fermionic case}\label{fopt}\label{fer}\label{sec:FGU}

A pure fermionic Gaussian state has a definite parity. For instance,
$\ket{00}$ and $\ket{01}$ both purify the vacuum of the first mode.
Although the fidelity is one, every even unitary on the second mode
gives zero overlap because the two purifications have opposite total
parities.
This example raises the following question.
\emph{If two given Gaussian purifications have the same total parity,
can an even Gaussian unitary on the ancilla always attain the fidelity?}
We show that the answer is yes.

\subsection{Fermionic Gaussian states and their purifications}

On $\ell$ modes we use the occupation basis
$\ket{\vb{x}}\coloneqq(\op a_1^\dagger)^{x_1}\cdots(\op a_\ell^\dagger)^{x_\ell}\vac$.
Writing $X_0,Y_0,Z_0$ for the Pauli matrices, our Majoranas are
\begin{equation}\label{fcar}
 \op c_{2j-1}\coloneqq \op a_j+\op a_j^\dagger=Z_0^{\otimes(j-1)}\otimes X_0\otimes\1,
 \qquad
 \op c_{2j}\coloneqq i(\op a_j^\dagger-\op a_j)=Z_0^{\otimes(j-1)}\otimes Y_0\otimes\1 .
\end{equation}
They satisfy
$\{\op c_j,\op c_k\}=2\delta_{jk}\I$. With $\op N\coloneqq\sum_j\op a_j^\dagger\op a_j$,
the parity operator is
$\op\Pi\coloneqq(-1)^{\op N}=\prod_j(-i\op c_{2j-1}\op c_{2j})$.

A density operator $\op\rho$ is \emph{even} if it commutes with $\op\Pi$.
In particular, both even and odd pure states have even density operators.
All odd Majorana moments of an even state vanish. Such a state is
\emph{Gaussian} if all its even moments are determined by its two-point
correlations according to \emph{Wick's rule}. For
$I=(i_1<\cdots<i_{2h})$, write $\op c_I$ for the ordered product and
$(\Gamma_\rho)_I$ for the principal submatrix. Our conventions are
\begin{equation}\label{wick}
 (\Gamma_\rho)_{jk}\coloneqq\frac{i}{2}\Tr\bigl(\op\rho[\op c_j,\op c_k]\bigr),
 \qquad i^h\Tr(\op\rho\,\op c_I)=\Pf\bigl((\Gamma_\rho)_I\bigr),
\end{equation}
where $\Pf$ denotes the Pfaffian.
The ordered Majorana monomials form a trace-orthogonal basis, so
$\Gamma_\rho$ determines the Gaussian state. Wick's rule is invariant
under orthogonal changes of frame.

Even Gaussian unitaries are generated by phases and the plane rotations
$\exp(\alpha\op c_j\op c_k/2)$, $j<k$. For the Majorana column $\op{\vb{c}}$,
the anticommutation relations give
\begin{equation}\label{faction}
 \opU^\dagger\op{\vb{c}}\,\opU=O\op{\vb{c}},\qquad
 \Gamma_{\opU\op\rho\opU^\dagger}=O\Gamma_\rho O^T,\qquad
 O\in\SO(2\ell).
\end{equation}
Plane rotations generate $\SO(2\ell)$, and the matrix basis property
gives uniqueness of the implementer up to phase.

A proper rotation reduces $\Gamma_\rho$ to blocks $\lambda_j\Omega_1$
with $\Omega_1$ as in \sectionref{sec:BQS} and signed $\lambda_j$.
Matching the moments in \eqref{wick} gives \cite[Eqs.~(17)--(19)]{bravyi}
\begin{equation}\label{fdiag}
 \op\rho_{\rm diag}
 =\prod_{j=1}^\ell\frac{\I+\lambda_j i\op c_{2j-1}\op c_{2j}}{2}
 =\bigotimes_{j=1}^\ell\diag(1-q_j,q_j),\qquad q_j\coloneqq\frac{1+\lambda_j}{2},
\end{equation}
since $i\op c_{2j-1}\op c_{2j}=2\op a_j^\dagger\op a_j-\I$.
Thus $|\lambda_j|\leq1$, the vacuum
block is $-\Omega_1$, and purity is equivalent to $\Gamma_\rho^2=-\1$.
For a pure Gaussian ket we write $p\in\{0,1\}$ for its parity bit.
Both parities are possible, with $(-1)^p=(-1)^\ell\Pf\Gamma_\rho$
by \eqref{wick}.

\paragraph{The sign in the canonical purification.}
Order all system modes before all ancillary modes. The joint Majoranas
are $\op c_j\otimes\I$ and $\op\Pi_\S\otimes\op c_k$. The strings cancel
in even ancillary products, so even ancillary gates act as
$\I_\S\otimes\opU$ and the marginal covariances are the diagonal
blocks of the joint covariance. Restricting \eqref{wick} shows that
the marginals are Gaussian. Projecting the last modes onto a pure
Gaussian state also leaves a Gaussian state on the remaining modes
whenever the outcome has nonzero probability \cite[Corollary~2]{bravyi}.

On two equal registers let $\op a_j,\op b_j$ be the physical annihilators in
this order. Set $\epsilon(k)\coloneqq(-1)^{k(k-1)/2}$ and
$\op J_\ell\coloneqq\epsilon(\op N)$ on one register. We use the
unnormalized vector
\begin{equation}\label{omega}
 \ket{\Omega_\ell}
 \coloneqq\prod_{j=1}^\ell(\I+\op a_j^\dagger\op b_j^\dagger)\vac
 =\sum_{\vb{x}}\epsilon(|\vb{x}|)\ket{\vb{x}}\otimes\ket{\vb{x}}=\kett{\op J_\ell}.
\end{equation}
Each occupied right creator crosses all later occupied left creators.
We thus set $\kett{\op M}^{\mathrm F}\coloneqq\kett{\op M\op J_\ell}$
and abbreviate $\op J_\ell$ to $\op J$. Ordinary vectorization gives
\begin{equation}\label{ftransfer}
 (\I\otimes\opU)\kett{\op M}^{\mathrm F}
 =\kett{\op M\op J\opU^T}
 =\kett{\op M\,\tau(\opU)}^{\mathrm F},\qquad
 \tau(\opU)\coloneqq\op J\opU^T\op J .
\end{equation}
On the parity sector $p\in\{0,1\}$, we have $\op J=i^{\op N-p}$.
Hence, for every even operator $\op B$,
\begin{equation}\label{fgauge}
 \op J\op B\op J=i^{\op N}\op B\,i^{-\op N}.
\end{equation}
Transposition reverses products and flips the signs of the even-indexed
Majoranas. Thus transposition and the number rotation in \eqref{fgauge}
preserve the even Gaussian group, as does $\tau$.

The canonical purification is
\begin{equation}\label{fcanonical}
 \ket{\psi_\rho^0}^{\mathrm F}\coloneqq\bigkett{\sqrt{\op\rho}}^{\mathrm F}.
\end{equation}
For \eqref{fdiag}, apply the commuting pair rotations
$\exp[\theta_j(\op a_j^\dagger\op b_j^\dagger-\op b_j\op a_j)]$ to the vacuum with
$\sin\theta_j=\sqrt{q_j}$ and $0\leq\theta_j\leq\pi/2$.
The signs in \eqref{omega} give \eqref{fcanonical}, including $q_j=0,1$.
Restoring the system frame by $\opV$ acts on the purification by
$\opV\otimes\tau(\opV^\dagger)$ by \eqref{ftransfer}. This proves
Gaussianity and even total parity
\cite[Sec.~4.2]{WalterWitteveen2025RandomPurification},
\cite[Lemma~C.1]{Chen2026}.

We now give the fermionic counterparts of
\autoref{prop:gaussian-purification-orbit}\ref{item:minimum-ancilla}
and~\ref{item:local-equivalence}, making the role of total parity explicit.

\begin{resultbox}[breakable=false]
\begin{proposition}[Fermionic Gaussian purifications]\label{fsize}
Let $\op\rho$ be an even Gaussian state on $n$ modes with covariance
matrix $\Gamma_\rho$ and parameters $\lambda_j$ as in \eqref{fdiag}.
Then the following hold.
\begin{enumerate}[label=(\roman*),ref=(\roman*),font=\normalfont\bfseries,
                  widest=ii,leftmargin=*,topsep=4pt,itemsep=3pt,parsep=0pt]
\item\label{item:fermionic-minimum-ancilla}
{\normalfont\bfseries Minimum number of ancillary modes.}
The minimum number of ancillary modes in a Gaussian purification
of $\op\rho$ is
\begin{equation}\label{frank}
 r(\op\rho)\coloneqq\#\{j:|\lambda_j|<1\}
 =\tfrac12\rank(\1+\Gamma_\rho^2).
\end{equation}
If $m\geq r(\op\rho)$ and $m>0$, either total parity can be chosen at preparation.
\item\label{item:fermionic-local-equivalence}
{\normalfont\bfseries Local equivalence.}
For each $m\geq r(\op\rho)$, two Gaussian purifications of $\op\rho$
on $m$ ancillary modes are related by an even Gaussian unitary acting
on the ancilla alone if and only if they have the same total parity.
\end{enumerate}
\end{proposition}
\end{resultbox}
\begin{proof}[Proof sketch]\leavevmode
\begin{enumerate}[label=(\roman*),font=\normalfont\bfseries,
                  widest=ii,leftmargin=*,topsep=3pt,itemsep=3pt,parsep=0pt]
\item One ancillary mode per mixed mode in \eqref{fdiag} is necessary and
sufficient \cite[Sec.~II.F]{windt}. For $m>0$, applying a single ancillary
Majorana at preparation reverses total parity while preserving Gaussianity
and the system marginal.
\item Write $p_i$ for the total parity bits and
$G_i=\left(\begin{smallmatrix}A_i&C_i\\-C_i^T&\Gamma_\rho\end{smallmatrix}\right)$
for the covariances, with ancillary indices first.
Purity gives $C_i^TC_i=\1+\Gamma_\rho^2$ and $A_iC_i=-C_i\Gamma_\rho$
\cite[Eqs.~(16)--(20a)]{boteroF}. Matching the pure ancillary modes extends the
isometry $C_1\vb{v}\mapsto C_2\vb{v}$ to an orthogonal $O$ with
$OC_1=C_2$ and $OA_1O^T=A_2$. Taking Pfaffians gives
$\det O=\Pf(G_2)/\Pf(G_1)=(-1)^{p_1+p_2}$. By \eqref{faction},
$O$ admits an even Gaussian lift exactly when $p_1=p_2$.\qedhere
\end{enumerate}
\end{proof}

\subsection{Fermionic Gaussian Uhlmann theorem}\label{sec:fermionic-theorem}

As in the proof of \autoref{theo:gaussian-uhlmann-main}, we reduce the
optimization to the local equivalence of two auxiliary Gaussian purifications.
In the fermionic case, \autoref{fsize}\ref{item:fermionic-local-equivalence}
requires us to verify that their total parities agree.

We now establish the fermionic counterpart of \autoref{lem:gaussian-kernel-product}
for the transition operator \eqref{eq:T}. The underlying closure property
of fermionic Gaussian states under contraction is standard
\cite[Sec.~II.B]{schuchBauer}. We recall the argument to make the signs
and the role of parity explicit.

\begin{lemma}[Fermionic Gaussian contraction]\label{lem:fermionic-transition}
Let $\ket{\Psi_\rho}$ and $\ket{\Psi_\sigma}$ be Gaussian purifications
on $n$ system modes and $m$ ancillary modes, with total parity bits
$p_\rho$ and $p_\sigma$. If the transition operator $\op T$ in
\eqref{eq:T} is nonzero, its normalized signed vectorization
$\kett{\op T}^{\mathrm F}/\|\op T\|_2$ is Gaussian with parity bit
$\delta=(p_\sigma+p_\rho)\bmod 2$.
\end{lemma}
\begin{proof}[Proof sketch]
Start with $\ket{\Psi_\sigma}\otimes\overline{\ket{\Psi_\rho}}$
in the order $(\S,L,\S',R)$, where $L,R$ are the respective ancillas.
Complex conjugation and tensor products of even Gaussian states
preserve Wick's rule.
Apply $\op\Pi_\S^\delta$ on $\S$ and $\op J_{n+m}$ on $(\S',R)$.
On the second factor $\op J_{n+m}=i^{\op N_{\S'}+\op N_R-p_\rho}$,
a number rotation up to phase. The fermionic permutation to
$(L,R,\S,\S')$ is Gaussian by \eqref{faction}. Contract the last two
registers against $\bra{\Omega_n}$.

The two system strings must coincide. Let $s$ be their common weight
and $a,b$ the weights in $L,R$. Moving $L$ past one system string and
$R$ past both contributes $(-1)^{sa+2sb}$. Since \mbox{$a+b\equiv\delta\pmod 2$},
the net sign is $(-1)^{s(a+\delta)}\epsilon(s+b)\epsilon(s)
=(-1)^{sb}\epsilon(s+b)\epsilon(s)=\epsilon(b)$.
By \eqref{eq:T}, the resulting coefficient matrix is
$\op R_\sigma^T\overline{\op R_\rho}\,\op J_m=\op T\op J_m$,
so the contraction gives $\kett{\op T}^{\mathrm F}$.
By \eqref{fcanonical}, $2^{-n/2}\ket{\Omega_n}$ is the even Gaussian
purification of $\I/2^n$. The contraction therefore preserves
Gaussianity and the total parity bit $\delta$.
\end{proof}

\begin{mainresultbox}[coltitle=white,colbacktitle=snsblue,colback=snsblue!3!white,colframe=snsblue]{Fermionic Gaussian Uhlmann theorem for prescribed purifications}
\begin{theorem}\label{allf}
Let $\op\rho$ and $\op\sigma$ be even Gaussian states on $n$ modes and let
$\ket{\Psi_\rho}$ and $\ket{\Psi_\sigma}$ be given Gaussian purifications
of $\op\rho$ and $\op\sigma$, respectively, on a common ancilla $\A$ of
$m\geq\max\{r(\op\rho),r(\op\sigma)\}$ modes.
If their total parity bits satisfy $p_\rho=p_\sigma$, then
\begin{equation}\label{fmax}
 F(\op\rho,\op\sigma)
 =\max_{\op U_\A\in\GF}
 \abs*{\bra{\Psi_\rho}(\I_\S\otimes\op U_\A)\ket{\Psi_\sigma}}^2 .
\end{equation}
If $p_\rho\ne p_\sigma$, every even ancillary unitary gives zero overlap.
\end{theorem}
\end{mainresultbox}
\begin{proof}
Even unitaries preserve total parity, proving the last assertion.
Let $t=\|\op T\|_2$ with $\op T$ as in \eqref{eq:T}. If $t=0$,
\eqref{fmax} follows from \eqref{tracestatement}. For $m=0$ the
identity suffices. Assume $m,t>0$.

The vectors $t^{-1}\kett{\op T}^{\mathrm F}$ and
$t^{-1}\kett{|\op T|}^{\mathrm F}$ have the same right marginal
$\op J_m\op\rho_T^T\op J_m$, where $\op\rho_T=\op T^\dagger\op T/t^2$.
By \autoref{lem:fermionic-transition}, the first vector is Gaussian with
parity bit $\delta$, so its marginal is Gaussian by \eqref{wick}.
Transposition and conjugation by $\op J_m$ preserve Gaussianity by
\eqref{fdiag} and \eqref{fgauge}. Hence $\op\rho_T$ is Gaussian and
the second vector, its canonical purification, is Gaussian and even
by \eqref{fcanonical}.

For $p_\rho=p_\sigma$, both purifications are even, so
\autoref{fsize}\ref{item:fermionic-local-equivalence} relates them by an
even Gaussian unitary $\opU$ on the left. Cancelling $t^{-1}$ and using
the injectivity of signed vectorization gives
\begin{equation}\label{eq:fermionic-optimality}
 (\opU\otimes\I)\kett{\op T}^{\mathrm F}
 =e^{i\phi}\kett{|\op T|}^{\mathrm F}
 \quad\Longleftrightarrow\quad
 \opU\op T=e^{i\phi}|\op T|.
\end{equation}
By \autoref{tracelemma}, $\opU$ attains $F(\op\rho,\op\sigma)$,
proving \eqref{fmax}.
\end{proof}

For opposite parities and $m>0$, applying one ancillary Majorana to
$\ket{\Psi_\sigma}$ reverses its parity. Thus allowing an odd operation
would restore the value $F(\op\rho,\op\sigma)$.

\Needspace{14\baselineskip}
\begin{proposition}[All even Gaussian maximizers]\label{prop:fermionic-maximizers}
If $p_\rho\ne p_\sigma$ or $F(\op\rho,\op\sigma)=0$, every even Gaussian
unitary is optimal. Otherwise, let $k=r(\op\rho_T)$ be the number of mixed
modes of $\op\rho_T$, so that $\rank\op T=\nobreak 2^k$.
Fix an even Gaussian maximizer $\op U_0$ with $\op U_0\op T=|\op T|$.
The maximizers are precisely $\op W\op U_0$, where $\op W\in\GF$ acts by a common phase
on the support of $\op\rho_T$. Modulo phase, they are parametrized by
$\mathrm U(m-k)$. The maximizer is unique up to a global phase if and
only if $k=m$, or equivalently, if and only if $\op T$ is invertible.
\end{proposition}
\begin{proof}
For a positive maximum, $\rank\op T=\rank\op\rho_T=2^k$ by \eqref{fdiag}.
By \eqref{eq:support}, $\op W\op U_0$ is optimal if and only if
$\op W|\op T|=e^{i\phi}|\op T|$. This gives the
stated condition since $\Ran|\op T|=\operatorname{supp}\op\rho_T$.
Equivalently, $\op W\otimes\I$ fixes the ray of
$\bigkett{\sqrt{\op\rho_T}}^{\mathrm F}$. Let $K$ be the cross block of
this purification and $\Gamma$ its left covariance. Purity gives
$KK^T=\1+\Gamma^2$, hence $\rank K=2k$ by \eqref{frank}.
By \eqref{wick} and \eqref{faction}, the rotation of $\op W$ must fix
$\Ran K$ pointwise and commute with $\Gamma$, and these conditions suffice.
On $(\Ran K)^\perp$ we have $\Gamma^2=-\1$, so taking $\Gamma$ as
multiplication by $i$ identifies this space with $\mathbb C^{m-k}$.
The orthogonal transformations commuting with $\Gamma$ on this space
are therefore precisely the elements of $\mathrm U(m-k)$. Each has real
determinant one and a unique even Gaussian lift up to phase.
\end{proof}

\begin{remark}[Uniqueness for faithful inputs]\label{rem:fermionic-faithful}
For faithful inputs and equal total parities, $\rank\op T=\rank\op X=2^n$
by the argument after \eqref{tracestatement}, so $k=n$.
For $m=n$, \eqref{eq:support} gives $\opU=e^{i\phi}|\op T|\op T^{-1}$,
proving uniqueness up to phase among \emph{all} ancillary unitaries.
For $m>n$, the even Gaussian maximizers modulo phase are parametrized by
$\mathrm U(m-n)$.

For the canonical pair \eqref{fcanonical}, $\op T=\tau(\op X)$ and
$|\op T|=\tau(\sqrt{\op Y})$. For a maximizer with positive overlap,
\eqref{eq:support} gives $\op X\tau(\opU)=\sqrt{\op Y}$ since $\tau$
reverses products. For faithful inputs this yields
\begin{equation}\label{ffullpolar}
 \tau(\opU)=\op X^\dagger\op Y^{-1/2} .
\end{equation}
This is the analogue of \eqref{eq:ansatz-polar-unitary} with the signed
transpose \eqref{ftransfer}. No closure is needed in finite dimension.
\end{remark}

\Needspace{11\baselineskip}
\section{Conclusions}\label{sec:disc}

For bosons, one may fix \emph{both} Gaussian purifications in advance and
still attain the fidelity by a Gaussian unitary on the ancilla. For fermions,
an even Gaussian unitary suffices if the two purifications have the same
total parity. Otherwise every even unitary gives zero overlap.
The proof relates two purifications of a \emph{single} auxiliary state
and needs no formula for Gaussian fidelity. For faithful
$n$-mode inputs and a positive maximum, the Gaussian maximizers on $m$
ancillary modes are parametrized by $\mathrm U(m-n)$ up to phase.
For $m=n$ the maximizer is unique up to phase, yet its limit as a
bosonic mode approaches the vacuum can depend on the path.

\Needspace{10\baselineskip}
\section*{Acknowledgements}
The authors thank Francesco Anna Mele and Leonardo Banchi for valuable discussions.

Ludovico~Lami acknowledges financial support from the European Union
(ERC StG ETQO, \mbox{Grant Agreement no.~101165230}).

\section*{Use of AI tools}
The writing and formalization of the results presented in this work
benefited from the assistance of ChatGPT-6 Astra (OpenAI).

\begingroup
\def\UrlFont{\small\ttfamily}
\bibliographystyle{alpha}
\bibliography{biblio}
\endgroup
\end{document}